\documentclass[journal]{IEEEtran}
\makeatletter
\providecommand{\abx@aux@refcontext}[1]{}
\providecommand{\abx@aux@defaultrefcontext}[1]{}
\providecommand{\abx@aux@sortscheme}[1]{}
\providecommand{\abx@aux@refsection}[1]{}
\providecommand{\abx@aux@cite}[1]{}
\providecommand{\abx@aux@segm}[3]{}
\makeatother
\usepackage{cite}
\usepackage{amsmath}
\usepackage{times}
\usepackage{epsfig}
\usepackage{graphicx}
\usepackage{amssymb}
\usepackage{tabularray}
\usepackage{booktabs}
\usepackage{algorithm}
\usepackage{multirow}
\usepackage{algorithmic}
\usepackage{stfloats}
\usepackage{longtable} 
\usepackage{float} 
\usepackage{url}
\usepackage{silence}
\usepackage{subcaption}
\usepackage{xurl}
\usepackage{afterpage}
\usepackage{comment}
\usepackage[hidelinks]{hyperref} 
\usepackage{xcolor}              
\hypersetup{colorlinks,%
	linkcolor=blue,%
	anchorcolor=blue,
	citecolor=blue}
\begin{document}
\bstctlcite{BSTcontrol}

\title{Multi-Modal Sensing-Assisted Beam Prediction in Low-Altitude Wireless Networks: A Cross-Modal Fusion Approach}

\author{Xiaotong~Zhao,~\IEEEmembership{Graduate~Student~Member,~IEEE,}
        Yuanhao~Cui,~\IEEEmembership{Member,~IEEE,}
        Ziye~Jia,~\IEEEmembership{Member,~IEEE,}
        Heng Liu, Chengwen Xing,~\IEEEmembership{Member,~IEEE,} and Xiaojun~Jing,~\IEEEmembership{Member,~IEEE}
\thanks{An earlier version of this work was presented at the
2026 IEEE International Conference on Communications (ICC),
Glasgow, U.K., May 2026 [DOI: 10.1109/ICC59461.2026.11588255].}

\thanks{Xiaotong Zhao, Yuanhao Cui, and Xiaojun Jing are with the School of Information and Communication Engineering, Beijing University of Posts and Telecommunications, Beijing 100876, China (\url{xiaotongzhao@bupt.edu.cn}; \url{yuanhao.cui@bupt.edu.cn}; \url{jxiaojun@bupt.edu.cn}).}

\thanks{Ziye Jia is with the College of Electronic and Information Engineering, Nanjing University of Aeronautics and Astronautics, Nanjing 211106, China, and also with the National Mobile Communications Research Laboratory, Southeast University, Nanjing, Jiangsu, 211111, China (e-mail: \url{jiaziye@nuaa.edu.cn}).}

\thanks{Heng Liu and Chengwen Xing are with the School of Information and Electronics, Beijing Institute of Technology, Beijing 100081, China (\url{heng_liu_bit_ee@163.com}; \url{chengwenxing@bit.edu.cn}).}

\thanks{\emph{Corresponding author: Yuanhao Cui.}}
}


\maketitle
\begin{abstract}
Accurate beam prediction is pivotal for sustaining reliable connectivity and high spectral efficiency within dynamic low-altitude wireless networks (LAWN). Nevertheless, conventional techniques frequently encounter limitations in modeling the complex inter-modal correlations across heterogeneous sensing sources, which restricts their effectiveness in intricate three-dimensional spaces. Addressing these constraints, we present a multi-modal sensing-assisted beam prediction framework that integrates visual and kinematic data through cross-modal fusion. Specifically, the architecture employs a Convolutional Neural Network (CNN) to mine hierarchical spatial features from visual images, while a Transformer-based encoder refines heterogeneous kinematic data into a compact latent representation. The resulting representations are integrated through a cross-attention-based fusion module for beam inference. Experimental evaluations on a real-world dataset demonstrate that our method achieves 79.72\% Top-$1$ accuracy, surpassing comparative baselines by 7.42\%–29.37\%, and achieves a Top-$3$ accuracy of 99.25\%. Beyond prediction accuracy, the proposed method also provides favorable Spectral Efficiency (SE) and Normalized Beamforming Gain (NBG) performance. These results demonstrate the effectiveness of combining visual context and kinematic information for beam prediction in LAWN.
\end{abstract}


\section{Introduction}
\IEEEPARstart{W}{ith} sixth-generation (6G) mobile communication networks increasingly expanding into integrated air--ground operation and the low-altitude economy, LAWN is emerging as a core hub supporting various intelligent aerial services \cite{low1, low2, low3, low4, uav}. As key mobile nodes in LAWN, Unmanned Aerial Vehicles (UAVs) are accelerating their evolution into highly autonomous aerial intelligent terminals in scenarios such as intelligent logistics and wide-area emergency rescue, leveraging their high mobility, on-demand deployment capabilities, and flexible aerial fields of view \cite{lowuav1, lowuav2, lowuav3}. Meanwhile, data-intensive tasks are driving unprecedented demands for wireless network throughput and spectral efficiency, such as real-time 4K/8K ultra-high-definition video backhaul and high-speed offloading of multi-modal onboard sensor data. To break through the bandwidth bottleneck of existing sub-6 GHz bands, millimeter-wave (mmWave) and terahertz (THz) bands, which are endowed with abundant spectral resources, have gradually emerged as important enabling technologies for LAWN construction, laying the physical layer foundation for realizing ubiquitous and high-speed air-to-ground connectivity \cite{thz1, thz2, mmWave1, mmWave2}. Meanwhile, integrated sensing and communications (ISAC) is evolving towards multifunctional perceptive networks and physical-layer digital twins, supporting emerging services such as human activity sensing \cite{zhang2025isacEvolution, cui2025perceptiveNetwork, cui2023dtPhysical, li2023harIsac}.

Nevertheless, the integration of high-frequency technologies into the LAWN environment introduces significant challenges regarding link robustness. While high-gain directional beamforming effectively compensates for severe path loss, the resulting narrow beamwidths increase system sensitivity to alignment errors. Unlike ground users, the UAV exhibits high mobility, where rapid three-dimensional displacement and abrupt attitude fluctuations, specifically pitch and roll during maneuvering flights, cause instantaneous variations in the relative geometric angles of the transceiver antenna arrays. Such minute angular deviations are often sufficient to displace the signal main lobe from the receiver, triggering severe beam misalignment and link degradation. Moreover, towering buildings and dynamic obstacles not only lead to frequent blockage of the Line-of-Sight (LOS) path but also induce strong irregular reflection and scattering, resulting in channel states that exhibit drastic time-varying characteristics, thereby causing a significant decline in effective communication capacity or even link interruption \cite{2-1}.

To mitigate these challenges and maintain precise beam alignment, conventional cellular networks typically rely on pilot-based exhaustive beam training mechanisms. Although these strategies remain effective in static or low-speed ground scenarios, they encounter critical performance bottlenecks in high-dynamic LAWN. First, as beamwidth narrows, the pilot overhead required for scanning increases linearly, thereby consuming substantial time-frequency resources that should be allocated for high-rate data transmission. More critically, the substantial processing latency inherent in such a passive and iterative search mechanism severely restricts the tracking of the rapid multidimensional mobility of the UAV, which often results in the optimal beam direction shifting before the scanning process is completed. Furthermore, due to a lack of perception regarding the physical environment, traditional methods cannot anticipate building blockages or multi-path interference, leading to frequent link interruptions and slow recovery in complex urban environments \cite{3-1, 3-2}.

In recent years, to overcome the limitations of traditional beam training, research has increasingly focused on sensing-assisted beam prediction, which aims to establish a mapping between sensing data and optimal beam indices to avoid excessive search overhead. For example, position-assisted \cite{position1, position2, position3}, vision-assisted \cite{vision1, vision2, vision3}, lidar-assisted \cite{lidar1, lidar2, lidar3}, and radar-assisted \cite{radar1, radar2, radar3} beam prediction approaches have been actively explored to enhance the accuracy and reliability of beam prediction. However, these single-modal approaches only capture a single dimension of the environment or user state, leading to robustness limitations, which has prompted extensive interest in multi-modal prediction methods that integrate heterogeneous information for complementary advantages. For example, Charan \textit{et al.} \cite{multi1} and Wang \textit{et al.} \cite{multi2} fused vision and position data, extracting image and GPS features via deep learning models for joint modeling, which reduced mmWave beam training while improving prediction robustness in complex scenarios.

The aforementioned methods \cite{position1, position2, position3, vision1, vision2, vision3, lidar1, lidar2, lidar3, radar1, radar2, radar3, multi1, multi2} mainly target V2X scenarios, where communication terminals typically move on a two-dimensional plane with relatively stable attitudes. In contrast, LAWN introduces more complex air-to-ground channels and highly dynamic three-dimensional mobility, which motivates dedicated investigations into UAV beam prediction. For example, Liu \textit{et al.} \cite{position1uav} and Nugroho \textit{et al.} \cite{position2uav} used position information with deep learning models such as LSTM to enable mmWave beam prediction and tracking for UAV; Zarei \textit{et al.} \cite{vision1uav} applied ResNet50 to Base Station (BS) images to extract environmental spatial semantic features for optimal beam prediction. In addition to these single-modal assisted methods, Yeo \textit{et al.} \cite{multi1uav} integrated camera images and GPS positions via a multi-modal sensing-aided approach using Poolformer to improve mmWave beam prediction efficiency in UAV communications. Related beam prediction strategies have also been explored in other mobile scenarios (e.g., vehicular URLLC and OTFS-enabled systems) \cite{mu2021predictive, yuan2023otfs}. However, these methods often neglect the UAV's unique nature as a highly maneuverable entity, where severe attitude fluctuations during flight rapidly alter both BS-captured visual features and antenna orientations. This geometric coupling between physical attitude and beam space creates a cross-modal feature mismatch that can reduce beam-prediction reliability in highly dynamic LAWN.

To address the beam alignment challenges in highly dynamic LAWN, this paper proposes a multi-modal sensing-assisted beam prediction architecture. The framework extracts visual features through CNNs and refines kinematic data via a Transformer-based feature encoder, with the resulting representations subsequently fused through a Cross-Attention mechanism for multi-modal feature integration. Specifically, the system employs CNNs as the visual frontend to transform high-dimensional pixel data captured at the BS into compact semantic vectors. For kinematic inputs encompassing position, altitude, three-dimensional velocity, and attitude angles (pitch and roll), the Transformer-based encoder transforms the heterogeneous UAV state information into a compact latent representation. At the modality interaction stage, the visual embedding serves as the Query, while the kinematic embedding provides the Key and Value in the Cross-Attention module. The resulting features are subsequently combined through residual fusion for beam classification. 

Specifically, we extend our previous work~\cite{zhao2025predictiv} by providing a more comprehensive experimental evaluation of the proposed framework, including systematic module-level ablation studies, broader baseline and single-modal comparisons, SE and NBG evaluations, performance analysis across different UAV velocity ranges and training-data proportions, and computational-complexity characterization. The key contributions of this paper are outlined as follows:
\begin{enumerate}
    \item We propose a multi-modal sensing-assisted beam prediction method for low-altitude wireless communication. By leveraging visual observations and UAV state measurements, the method infers beam candidates without online exhaustive beam sweeping, thereby reducing the associated search overhead.
    
    \item We develop a cross-modal fusion framework that combines a CNN-based visual encoder with a Transformer-based kinematic feature encoder. A multi-head cross-attention operator and residual fusion are used to integrate the two modality representations before beam classification.
    
    \item We evaluate the proposed method on the real-world DeepSense 6G~\cite{deepsense6G} dataset. Under the considered experimental settings, the proposed model achieves higher Top-$1$ and Top-$3$ accuracies than the evaluated baselines and also provides favorable SE and NBG performance.
\end{enumerate}

The remaining sections of this paper are arranged as follows. Section I introduces the background, motivation, and related work. Section II develops the system model and problem formulation. Section III details the proposed multi-modal beam prediction architecture. Section IV evaluates its performance on real-world data. Section V concludes the paper.
\section{System Model and Problem Formulation}
\subsection{System Model}
\begin{figure}[t]
    \centering
    \includegraphics[width=0.9\linewidth]{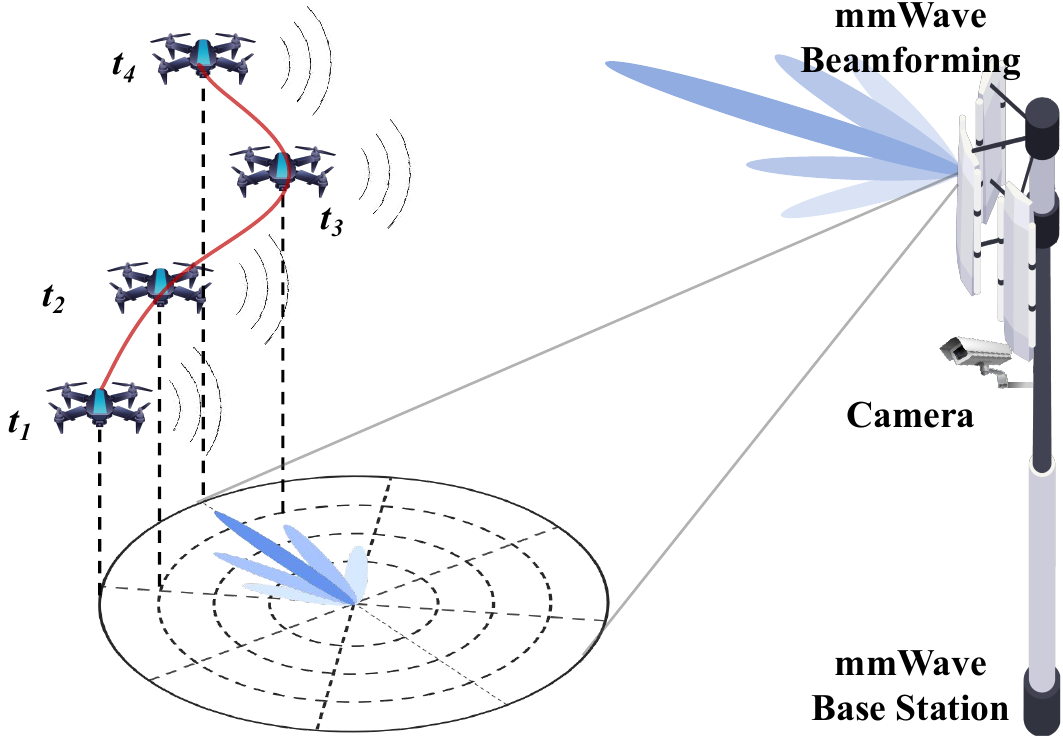}
    \caption{System model of multi-modal mmWave communication in an air-ground cooperative network. The BS employs an RGB camera for visual sensing, while the UAV feeds back states including GPS and IMU data to assist beam prediction.}
    \label{fig:0-UAV-BS}
\end{figure}

The investigated scenario involves a mmWave communication system within an air-ground cooperative network, as illustrated in Fig.~\ref{fig:0-UAV-BS}. The system architecture comprises a ground BS equipped with an RGB camera and an $N_{\text{ant}}$-element uniform linear array (ULA), and a UAV featuring a quasi-omni antenna, a GPS receiver, and an Inertial Measurement Unit (IMU). The multi-modal observation at time $t$ is represented by $\mathcal{D}[t] = \{\mathbf{V}[t], \mathbf{U}[t]\}$, where $\mathbf{V}[t] \in \mathbb{R}^{H \times W \times 3}$ represents the RGB images captured by the BS camera to provide environmental context, such as obstacles and the relative location of the UAV, while $\mathbf{U}[t] \in \mathbb{R}^{8}$ denotes the state vector comprising GPS coordinates, altitude, 3D velocity, and attitude angles (pitch and roll).

We define the set of subcarriers for Orthogonal Frequency Division Multiplexing (OFDM) transmission as $\mathcal{K} = \{1, \dots, N_{\text{sub}}\}$. To overcome the severe path loss characteristic of mmWave frequencies, the BS employs beamforming techniques. Let $\mathcal{C} = \{\mathbf{w}_1, \dots, \mathbf{w}_Q\}$ denote the predefined beamforming codebook of size $Q$, where $\mathbf{w}_m \in \mathbb{C}^{N_{\text{ant}} \times 1}$ represents the $m$-th beam steering vector.

Unlike low-frequency channels rich in scattering, the mmWave channel is typically sparse in the angular domain. Based on ray-tracing principles, the frequency-domain channel vector $\mathbf{h}_k[t] \in \mathbb{C}^{N_{\text{ant}} \times 1}$ for the $k$-th subcarrier at time slot $t$ can be modeled as a superposition of $L$ propagation paths:
\begin{equation}
    \mathbf{h}_k[t] = \sqrt{\frac{N_{\text{ant}}}{L}} \sum_{l=1}^{L} \alpha_l[t] e^{-j \psi_{k,l}[t]} \mathbf{a}_{\text{BS}}(\phi_l[t]),
    \label{eq:1}
\end{equation}
where $L$ denotes the total number of multipath components (MPCs). For the $l$-th path, $\alpha_l[t]$ represents the complex path gain, $\phi_l[t]$ is the Angle of Departure (AoD), and $\psi_{k,l}[t]$ denotes the frequency-dependent phase shift induced by propagation delay. The term $\mathbf{a}_{\text{BS}}(\cdot)$ denotes the array response vector of the BS. For a ULA, it is defined as:
\begin{equation}
    \mathbf{a}_{\text{BS}}(\phi) = \frac{1}{\sqrt{N_{\text{ant}}}} \left[ 1, e^{-j \pi \sin(\phi)}, \dots, e^{-j (N_{\text{ant}}-1) \pi \sin(\phi)} \right]^T,
    \label{eq:2}
\end{equation}
Note that $(\cdot)^T$ denotes the transpose operation.

During the transmission, let $\mathbf{w}[t] \in \mathcal{C}$ denote the specific beamforming vector selected by the BS at time $t$. The received signal $y_k[t]$ at the UAV for the $k$-th subcarrier is given by:
\begin{equation}
    y_k[t] = \mathbf{h}_k^T[t] \mathbf{w}[t] s + z_k[t],
    \label{eq:3}
\end{equation}
where $s$ represents the transmitted data symbol with transmit power $\mathbb{E}[|s|^2] = P_{\text{tx}}$, and $z_k[t] \sim \mathcal{N}_\mathbb{C}(0, \sigma_n^2)$ denotes the complex Gaussian noise.

The beam selection problem aims to maximize the receive Signal-to-Noise Ratio (SNR). The optimal beam index $q^\star[t]$ is determined by maximizing the beamforming gain across all subcarriers:
\begin{equation}
    q^\star[t] = \arg \max_{m \in \{1, \dots, Q\}} \left( \frac{1}{N_{\text{sub}}} \sum_{k=1}^{N_{\text{sub}}} \left| \mathbf{h}_k^T[t] \mathbf{w}_m \right|^2 \right) \cdot \frac{P_{\text{tx}}}{\sigma_n^2},
    \label{eq:4}
\end{equation}
\subsection{Problem Formulation and Mathematical Mapping}
Traditional beam sweeping requires iterating through all $Q$ candidates, causing significant latency overhead in dynamic UAV environments. To address this, we reformulate the beam selection into a multi-class classification task. Building upon the multi-modal observations $\mathcal{D}[t]$ defined in Section II-A, we aim to construct a neural network function $\Psi(\cdot)$ parameterized by $\theta$. This function predicts the probability distribution over the codebook directly from the sensing data:
\begin{equation}
    \hat{\mathbf{p}}[t] = \Psi_{\theta}(\mathcal{D}[t]), \quad \text{s.t.} \sum_{m=1}^Q \hat{p}_m[t] = 1,
    \label{eq:5}
\end{equation}
where $\hat{p}_m[t]$ indicates the predicted probability that the $m$-th beam is optimal.
\begin{figure*}[t]
    \centering
    \includegraphics[width=1\textwidth]{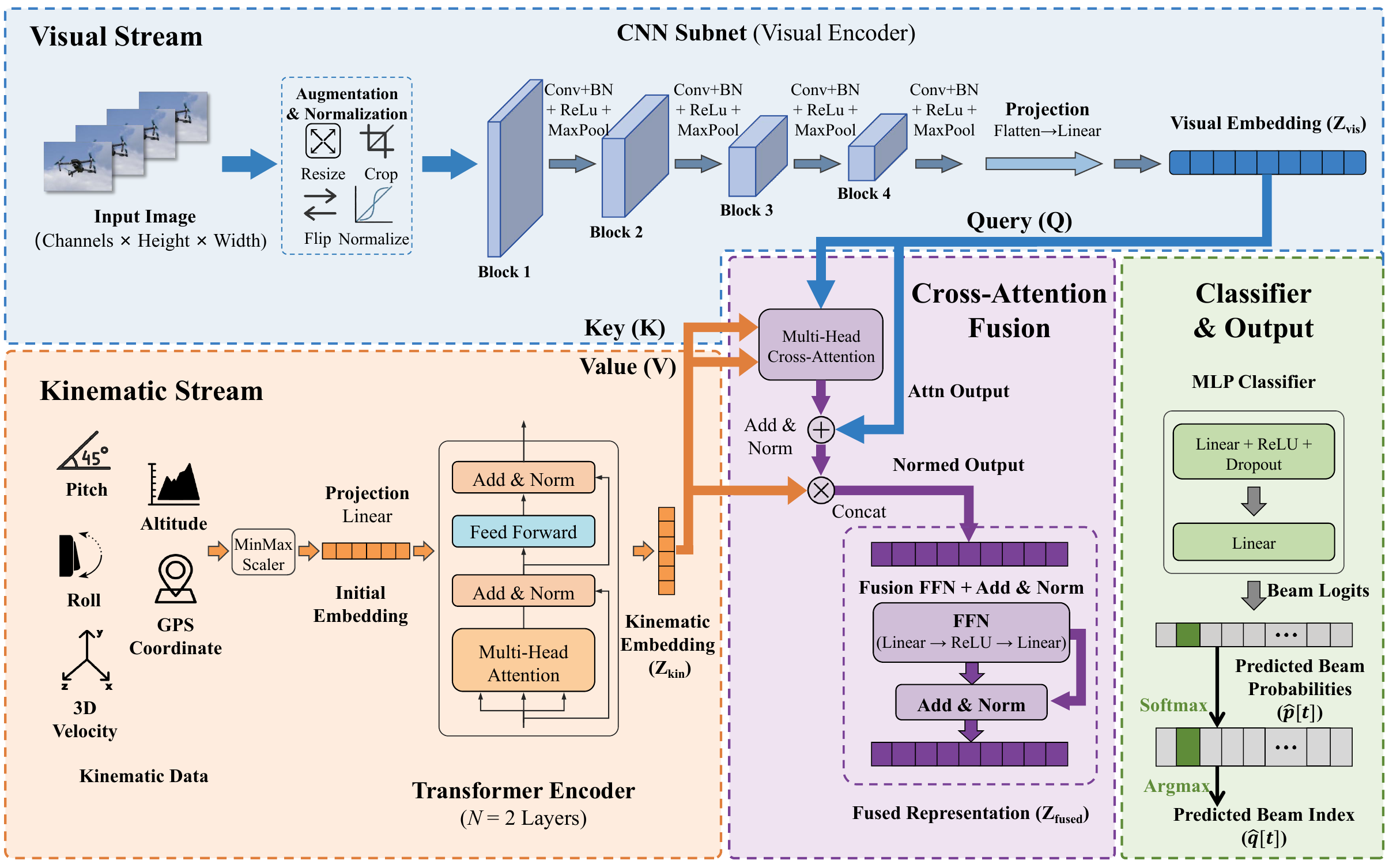}
    \caption{Diagram of the developed multi-modal sensing-assisted beam prediction framework. A CNN-based visual encoder and a Transformer-based kinematic feature encoder are integrated through a learned cross-modal fusion module for beam classification.}
    \label{fig:0-Model}
\end{figure*}
\subsection{Learning Objective and Optimization}
The primary objective of the proposed framework is to construct a non-linear mapping function that predicts the optimal beam index directly from the observed multi-modal data. Let $\Psi_{\theta}(\cdot)$ denote the deep neural network parameterized by $\theta$. The mapping relationship can be formulated as:
\begin{equation}
    \Psi_{\theta}: \mathcal{D}[t] \rightarrow \hat{\mathbf{p}}[t],
    \label{eq:6}
\end{equation}
where $\hat{\mathbf{p}}[t] = [\hat{p}_1[t], \dots, \hat{p}_Q[t]]^T$ represents the predicted probability distribution vector over the codebook $\mathcal{C}$. Each element $\hat{p}_m[t] \in [0, 1]$ indicates the likelihood that the $m$-th beam $\mathbf{w}_m$ is the optimal candidate.

During the inference phase, the model selects the beam index $\hat{q}[t]$ corresponding to the highest predicted probability:
\begin{equation}
    \hat{q}[t] = \arg \max_{m \in \{1, \dots, Q\}} \hat{p}_m[t], \quad \mathbf{w}_{\text{pred}}[t] = \mathbf{w}_{\hat{q}[t]},
    \label{eq:7}
\end{equation}

To train the network, the beam alignment task is formulated as a multi-class classification problem. Let $q^\star[t]$ denote the ground truth beam index derived from Eq.~(\ref{eq:4}). We represent this label using a one-hot encoded vector $\mathbf{y}[t] \in \{0,1\}^Q$, where the $q^\star[t]$-th element is 1 and all others are 0.
The optimization goal is to update the parameter set $\theta$ by minimizing the Categorical Cross-Entropy (CCE) loss over a training dataset of size $N_{train}$:
\begin{equation}
    \mathcal{L}(\theta) = -\frac{1}{N_{train}} \sum_{n=1}^{N_{train}} \sum_{m=1}^{Q} y_{n,m} \log(\hat{p}_{n,m}),
    \label{eq:8}
\end{equation}
where $y_{n,m}$ and $\hat{p}_{n,m}$ denote the ground truth indicator and the predicted probability for the $m$-th beam of the $n$-th sample, respectively. By minimizing (\ref{eq:8}), the model learns to align the predicted beam direction with the dominant propagation path. Consequently, this approach circumvents the need for exhaustive beam sweeping, thereby achieving accurate and low-overhead beam alignment in dynamic UAV communication scenarios.
\section{Proposed Multi-modal Beam Prediction: A CNN–Transformer Cross-Attention Approach}
As illustrated in Fig.~\ref{fig:0-Model}, the developed model is formulated to infer the optimal beam index $q^\star[t]$ from the multi-modal sensing observation $\mathcal{D}[t]$. The entire framework is comprised of four primary components: (1) preprocessing of multi-modal data, (2) extraction of visual features via CNN, (3) extraction of kinematic features using a Transformer, and (4) Cross-Attention fusion followed by classification. The complete training pipeline, which coordinates these modules to optimize the beam prediction objective, is summarized in Algorithm~\ref{alg:training}. The detailed design and implementation for each part are presented below.

\subsection{Multi-modal Data Preprocessing}
\subsubsection{Visual Data Preprocessing}
In the context of LAWN, the camera on the BS is usually directed upwards to ensure the UAV is captured within its view. Consequently, the collected RGB images are frequently subject to lighting fluctuations, dynamic weather conditions including fog, clouds, or sunlight reflection, and significant changes in perspective due to the movement of the UAV. These environmental factors result in considerable visual noise and diversity, which may reduce the robustness of the feature extraction process.

To address these issues and improve generalization, a sequence of data augmentation and normalization steps is implemented. The preprocessing workflow enforces a fixed spatial resolution of $224 \times 224$ pixels for all input images to ensure dimensional uniformity. Subsequently, random horizontal flipping and random cropping with a padding of 16 pixels are applied to mimic various camera angles and partial occlusions. Finally, pixel intensity values are scaled to the range $[0, 1]$ and standardized based on the ImageNet mean and standard deviation:
\begin{equation}
    \hat{\mathbf{V}}[t] = \frac{\mathbf{V}[t] - \boldsymbol{\mu}_{\text{img}}}{\boldsymbol{\sigma}_{\text{img}}},
    \label{eq:9}
\end{equation}
where $\boldsymbol{\mu}_{\text{img}} = [0.485, 0.456, 0.406]$ and $\boldsymbol{\sigma}_{\text{img}} = [0.229, 0.224, 0.225]$. This preprocessing routine enhances invariance to illumination changes, ensures a stable gradient distribution during training, and expedites model convergence.

\subsubsection{Kinematic Data Processing}
Complementing the visual data, the acquired measurements regarding UAV positioning and motion-attitude are derived from diverse onboard sensors, each operating with distinct physical principles and units. Let $\mathbf{U}[t] \in \mathbb{R}^{8}$ represent the kinematic feature vector, which consists of GPS coordinates, altitude, 3D velocity, and attitude angles (pitch and roll). The resulting multi-modal dataset displays significant differences in scale, range, and noise distribution, which could negatively affect the stability of model training and impede cross-modal feature fusion.

To guarantee compatibility among these heterogeneous sensor readings, the kinematic feature vector $\mathbf{U}[t]$ is normalized via min–max scaling:
\begin{equation}
    \hat{\mathbf{U}}[t] = \frac{\mathbf{U}[t] - \mathbf{u}_{\min}}{\mathbf{u}_{\max} - \mathbf{u}_{\min}},
    \label{eq:10}
\end{equation}
Here, $\mathbf{u}_{\min}$ and $\mathbf{u}_{\max}$ indicate the minimum and maximum feature values recorded in the training set. This normalization step ensures that every kinematic feature is mapped onto a uniform interval of $[0,1]$, thereby preventing attributes with large numerical magnitudes from dominating the learning process. Furthermore, aligning the feature scales before kinematic encoding promotes stable optimization and provides numerically compatible inputs for the subsequent cross-modal fusion stage.

\subsection{Feature Extraction Modules}
\subsubsection{CNN Visual Encoder}
Notably, visual data provide abundant spatial cues and hierarchical structures ranging from local textures to global semantic information. CNNs are highly effective at extracting such multi-scale features through local connectivity and weight sharing, which helps to improve generalization and mitigate overfitting. Their inherent translation invariance also ensures robustness against variations in UAV position within the visual frame.
\begin{figure*}[t]
    \centering    \includegraphics[width=1\textwidth]{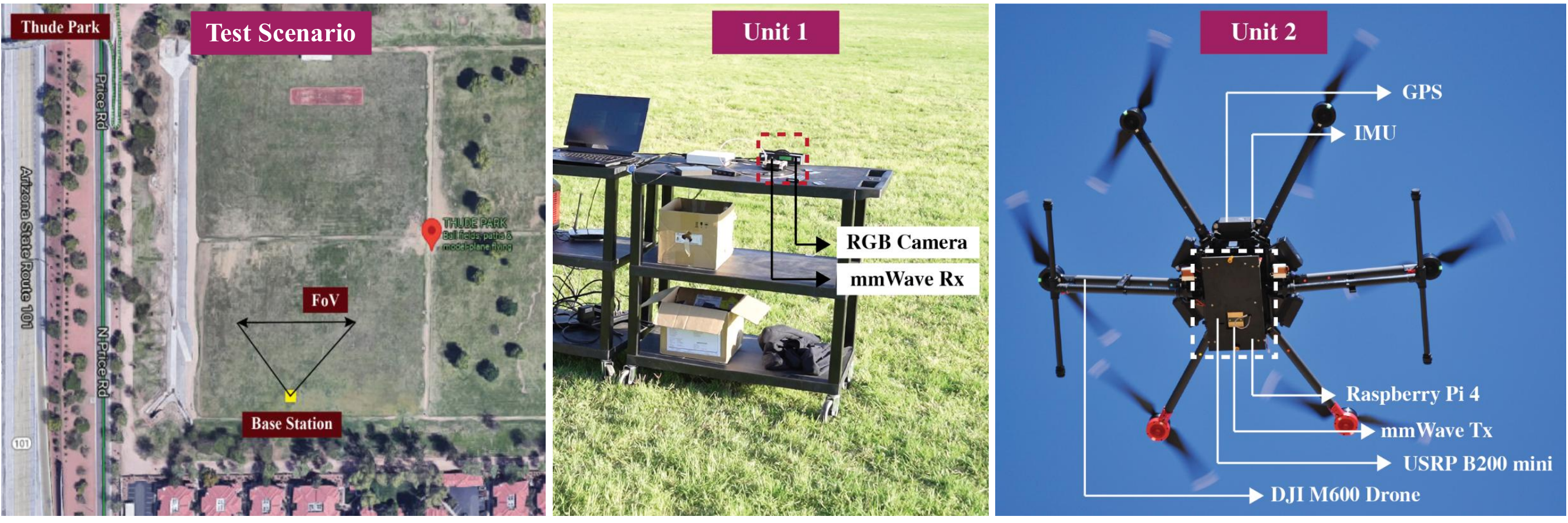}
    \caption{The experimental configuration for real-world multi-modal data collection, derived from \cite{deepsense6G}, is depicted. This setup features a stationary BS (Unit 1) integrated with an RGB camera and a mmWave receiving array, alongside a mobile UAV (Unit 2) that feeds back GPS coordinates, IMU-based motion states, and mmWave transmissions.}
    \label{fig:0-Test-Scenario}
\end{figure*}

The visual feature extraction architecture is built upon a core backbone of four convolutional layers. Every convolutional layer is followed immediately by batch normalization, a ReLU activation function, and a max-pooling operation. The preprocessed RGB image input is formulated as a tensor with dimensions $[3, 224, 224]$. The first convolutional layer employs 64 filters of size $3 \times 3$, generating a feature map of dimensions $[64, 224, 224]$, which is followed by a $2 \times 2$ max pooling layer that downsamples the output to $[64, 112, 112]$ to reduce computational load while retaining key features. The second layer expands the channel depth to 128, producing an output of $[128, 56, 56]$ to capture more complex spatial dependencies. The third layer further increases representational depth to $[256, 28, 28]$, focusing on semantically significant structures relevant to beam prediction. Finally, the fourth layer extracts high-level semantic features with dimensions $[512, 14, 14]$, where spatial resolution is reduced while abstract information density increases. The final feature map is flattened and projected through a fully connected layer to obtain a $d_{\text{model}}$-dimensional visual embedding $\mathbf{Z}_{\text{vis}} \in \mathbb{R}^{d_{\text{model}}}$, where $d_{\text{model}}=512$. This compact representation is used in the subsequent multi-modal fusion stage.

\subsubsection{Transformer Kinematic Encoder}
The kinematic state contains heterogeneous information describing the UAV position, altitude, three-dimensional velocity, and attitude angles (pitch and roll). To obtain a compact representation of these physical states, we employ a Transformer-based kinematic encoder to transform and refine the normalized kinematic features in a latent feature space.

The normalized kinematic vector $\hat{\mathbf{U}}[t] \in \mathbb{R}^{8}$ is first projected into a $d_{\text{model}}$-dimensional latent representation:
\begin{equation}
    \mathbf{H}^{0} = \hat{\mathbf{U}}[t]\mathbf{W}_{\text{in}} + \mathbf{b}_{\text{in}},
    \label{eq:11}
\end{equation}
where $\mathbf{W}_{\text{in}}$ and $\mathbf{b}_{\text{in}}$ denote the weight matrix and bias of the projection layer, respectively.

The projected representation is subsequently processed by two Transformer encoder layers. Each encoder layer consists of a multi-head attention module, a feed-forward network, residual connections, and layer normalization. For the $l$-th encoder layer, the query, key, and value representations are obtained as
\begin{equation}
    \mathbf{Q} = \mathbf{H}^{l}\mathbf{W}_{Q}, \quad
    \mathbf{K} = \mathbf{H}^{l}\mathbf{W}_{K}, \quad
    \mathbf{V} = \mathbf{H}^{l}\mathbf{W}_{V},
    \label{eq:12}
\end{equation}
where $\mathbf{W}_{Q}$, $\mathbf{W}_{K}$, and $\mathbf{W}_{V}$ are learnable projection matrices. The output of each attention head is calculated as
\begin{equation}
    \text{head}_{i}
    =
    \text{Attention}(\mathbf{Q},\mathbf{K},\mathbf{V})
    =
    \text{softmax}
    \left(
    \frac{\mathbf{Q}\mathbf{K}^{\top}}{\sqrt{d_{k}}}
    \right)
    \mathbf{V},
    \label{eq:13}
\end{equation}
where $d_{k}$ denotes the feature dimension of each attention head. The outputs of the eight attention heads are concatenated and linearly projected as
\begin{equation}
    \text{MultiHead}(\mathbf{H}^{l})
    =
    \text{Concat}
    (\text{head}_{1},\ldots,\text{head}_{8})
    \mathbf{W}_{O},
    \label{eq:14}
\end{equation}
where $\mathbf{W}_{O}$ denotes the output projection matrix.

Residual connections and layer normalization are applied to the attention and feed-forward sublayers to facilitate stable feature transformation. After two encoder layers, the module produces a refined kinematic embedding
$\mathbf{Z}_{\text{kin}} \in \mathbb{R}^{d_{\text{model}}}$,
which compactly encodes the UAV position, velocity, altitude, and attitude information and is subsequently provided to the cross-modal fusion module.

\subsection{Cross-Attention Fusion and Classification Module}
\subsubsection{Cross-Attention Fusion}
To combine the complementary information provided by the visual and kinematic modalities, we employ a multi-head Cross-Attention module followed by residual feature fusion. The visual embedding captures spatial and environmental information from the RGB image, while the kinematic embedding encodes the UAV position, velocity, altitude, and attitude information. The fusion module integrates these two embeddings before beam classification.

Given the visual embedding $\mathbf{Z}_{\text{vis}}$ and the kinematic embedding $\mathbf{Z}_{\text{kin}}$, the visual embedding is used as the Query ($\mathbf{Q}_{\text{vis}}$), whereas the kinematic embedding provides the Key ($\mathbf{K}_{\text{kin}}$) and Value ($\mathbf{V}_{\text{kin}}$). The corresponding Cross-Attention output is computed as
\begin{equation}
    \mathbf{A}_{\text{cross}}
    =
    \text{softmax}
    \left(
    \frac{
    \mathbf{Q}_{\text{vis}}
    (\mathbf{K}_{\text{kin}})^{\top}
    }{
    \sqrt{d_k}
    }
    \right)
    \mathbf{V}_{\text{kin}},
    \label{eq:15}
\end{equation}
where $d_k$ denotes the feature dimension of each attention head. In this formulation, the visual and kinematic embeddings are projected into the attention space through learnable Query, Key, and Value transformations, allowing the kinematic information to be incorporated into the visual embedding.

The Cross-Attention output $\mathbf{A}_{\text{cross}}$ is then combined with the original visual embedding through a residual connection followed by layer normalization:
\begin{equation}
    \tilde{\mathbf{Z}}_{\text{vis}}
    =
    \text{LayerNorm}
    \left(
    \mathbf{Z}_{\text{vis}}
    +
    \mathbf{A}_{\text{cross}}
    \right),
    \label{eq:16}
\end{equation}
where $\tilde{\mathbf{Z}}_{\text{vis}}$ denotes the visual embedding after incorporating the kinematic feature transformation. The resulting embedding is subsequently concatenated with the original kinematic embedding along the feature dimension:
\begin{equation}
    \mathbf{Z}_{\text{cat}}
    =
    \text{Concat}
    \left(
    \tilde{\mathbf{Z}}_{\text{vis}},
    \mathbf{Z}_{\text{kin}}
    \right).
    \label{eq:17}
\end{equation}

To further integrate the concatenated multi-modal features, a fusion Feed-Forward Network (FFN) is applied together with a residual connection and layer normalization:
\begin{equation}
    \mathbf{Z}_{\text{fused}}
    =
    \text{LayerNorm}
    \left(
    \mathbf{Z}_{\text{cat}}
    +
    \text{FFN}_{\text{fuse}}
    \left(
    \mathbf{Z}_{\text{cat}}
    \right)
    \right),
    \label{eq:18}
\end{equation}
producing the fused representation
$\mathbf{Z}_{\text{fused}} \in \mathbb{R}^{2d_{\text{model}}}$.
This representation jointly incorporates the visual context and UAV kinematic information and is subsequently provided to the classifier for beam prediction.
\begin{algorithm}[t]
\caption{Training Procedure of Multi-modal Beam Prediction Network}
\label{alg:training}
\begin{algorithmic}[1]
\REQUIRE 
    Training set $\mathcal{D} = \{(\mathbf{V}_n, \mathbf{U}_n, y_n)\}_{n=1}^{N}$, Batch size $B$, Epochs $E$, Learning rate $\eta$.
\ENSURE 
    Optimized model parameters $\Theta^*$.

\STATE \textbf{Initialize:} 
    Model parameters $\Theta = \{\theta_{\text{cnn}}, \theta_{\text{trans}}, \theta_{\text{fusion}}, \theta_{\text{cls}}\}$.

\FOR{epoch $e = 1$ to $E$}
    \STATE Shuffle $\mathcal{D}$.
    \FOR{each batch $b=1$ to $N/B$}
        \STATE \textbf{Data Loading \& Preprocessing:}
        \STATE Sample batch $(\mathbf{V}_b, \mathbf{U}_b, \mathbf{y}_b)$.
        \STATE $\hat{\mathbf{V}}_b \leftarrow \text{Normalize}(\text{Augment}(\text{Resize}(\mathbf{V}_b)))$ via Eq. (\ref{eq:9}).
        \STATE $\hat{\mathbf{U}}_b \leftarrow \text{MinMaxScale}(\mathbf{U}_b)$ via Eq. (\ref{eq:10}).

        \STATE \textbf{Feature Extraction:}
        \STATE $\mathbf{Z}_{\text{vis}} \leftarrow \text{CNN}_{\theta_{\text{cnn}}}(\hat{\mathbf{V}}_b)$.
        \STATE $\mathbf{Z}_{\text{kin}} \leftarrow \text{Transformer}_{\theta_{\text{trans}}}(\text{Linear}(\hat{\mathbf{U}}_b))$ via Eq. (\ref{eq:11}), (\ref{eq:12}), (\ref{eq:13}), (\ref{eq:14}).

\STATE \textbf{Cross-Attention Fusion:}
\STATE $\mathbf{A}_{\text{cross}} \leftarrow
\text{CrossAttn}(\mathbf{Q}=\mathbf{Z}_{\text{vis}},
\mathbf{K}=\mathbf{Z}_{\text{kin}},
\mathbf{V}=\mathbf{Z}_{\text{kin}})$ via Eq. (\ref{eq:15}).

\STATE $\tilde{\mathbf{Z}}_{\text{vis}} \leftarrow
\text{LayerNorm}(\mathbf{Z}_{\text{vis}}+\mathbf{A}_{\text{cross}})$
via Eq. (\ref{eq:16}).

\STATE $\mathbf{Z}_{\text{cat}} \leftarrow
\text{Concat}(\tilde{\mathbf{Z}}_{\text{vis}},
\mathbf{Z}_{\text{kin}})$
via Eq. (\ref{eq:17}).

\STATE $\mathbf{Z}_{\text{fused}} \leftarrow
\text{LayerNorm}(\mathbf{Z}_{\text{cat}}+
\text{FFN}(\mathbf{Z}_{\text{cat}}))$
via Eq. (\ref{eq:18}).

\STATE \textbf{Prediction \& Optimization:}
\STATE $\mathbf{s}_b \leftarrow
\text{MLP}_{\theta_{\text{cls}}}
(\mathbf{Z}_{\text{fused}})$.

\STATE $\mathcal{L} \leftarrow
\text{CrossEntropy}(\mathbf{s}_b,\mathbf{y}_b)$
via Eq. (\ref{eq:8}).

\STATE $\Theta \leftarrow \Theta-\eta\cdot\nabla_{\Theta}\mathcal{L}$.
    \ENDFOR
    \STATE Update $\eta$ via scheduler.
\ENDFOR
\RETURN $\Theta^*$.
\end{algorithmic}
\end{algorithm}
\subsubsection{Classifier Design}
The fused representation $\mathbf{Z}_{\text{fused}}$ is processed by a two-layer classifier that maps it to the $Q=64$ beam indices in codebook $\mathcal{C}$. The first layer projects the 1024-dimensional features into a latent space with ReLU and dropout, while the second outputs logits for beam prediction. The predicted probability distribution $\hat{\mathbf{p}}[t]$ is given by:
\begin{equation}
    \hat{\mathbf{p}}[t] = \text{softmax}\left( \mathbf{W}_2 \cdot \text{Dropout}(\sigma(\mathbf{W}_1 \mathbf{Z}_{\text{fused}} + \mathbf{b}_1)) + \mathbf{b}_2 \right),
    \label{eq:19}
\end{equation}
where $\sigma(\cdot)$ denotes the ReLU activation function, and $\mathbf{W}_1, \mathbf{W}_2$ are the weight matrices. The predicted beam index is then obtained by selecting the class with the highest probability according to Eq.~(\ref{eq:7}).

\section{Experimental Results}
\subsection{Dataset and Configuration}
To assess the efficacy of the proposed framework, numerical evaluations are conducted on the DeepSense 6G Scenario 23 dataset~\cite{deepsense6G}, as depicted in Fig.~\ref{fig:0-Test-Scenario}. This dataset comprises a total of 11,387 samples, each integrating RGB images captured by a stationary BS with the UAV's multi-modal kinematic states, including GPS coordinates, altitude, 3D velocity vectors, and attitude angles (pitch and roll), alongside the corresponding ground truth optimal beam labels~\cite{deepsense6G}. All experiments are implemented using PyTorch~\cite{paszke2019pytorch} on a workstation equipped with an NVIDIA RTX 4090 GPU. The model is trained for 100 epochs using the Adam optimizer~\cite{kingma2015adam} with a batch size of 32. We employ a stepwise decay learning rate schedule, initializing at $1\times10^{-4}$ and reducing the rate at epochs 30, 60, and 90. The dataset is randomly partitioned into training and testing sets comprising 80\% and 20\% of the data respectively, with the model optimized via the Cross Entropy loss function.
\begin{figure}[t]
    \centering
    \includegraphics[width=0.5\textwidth]{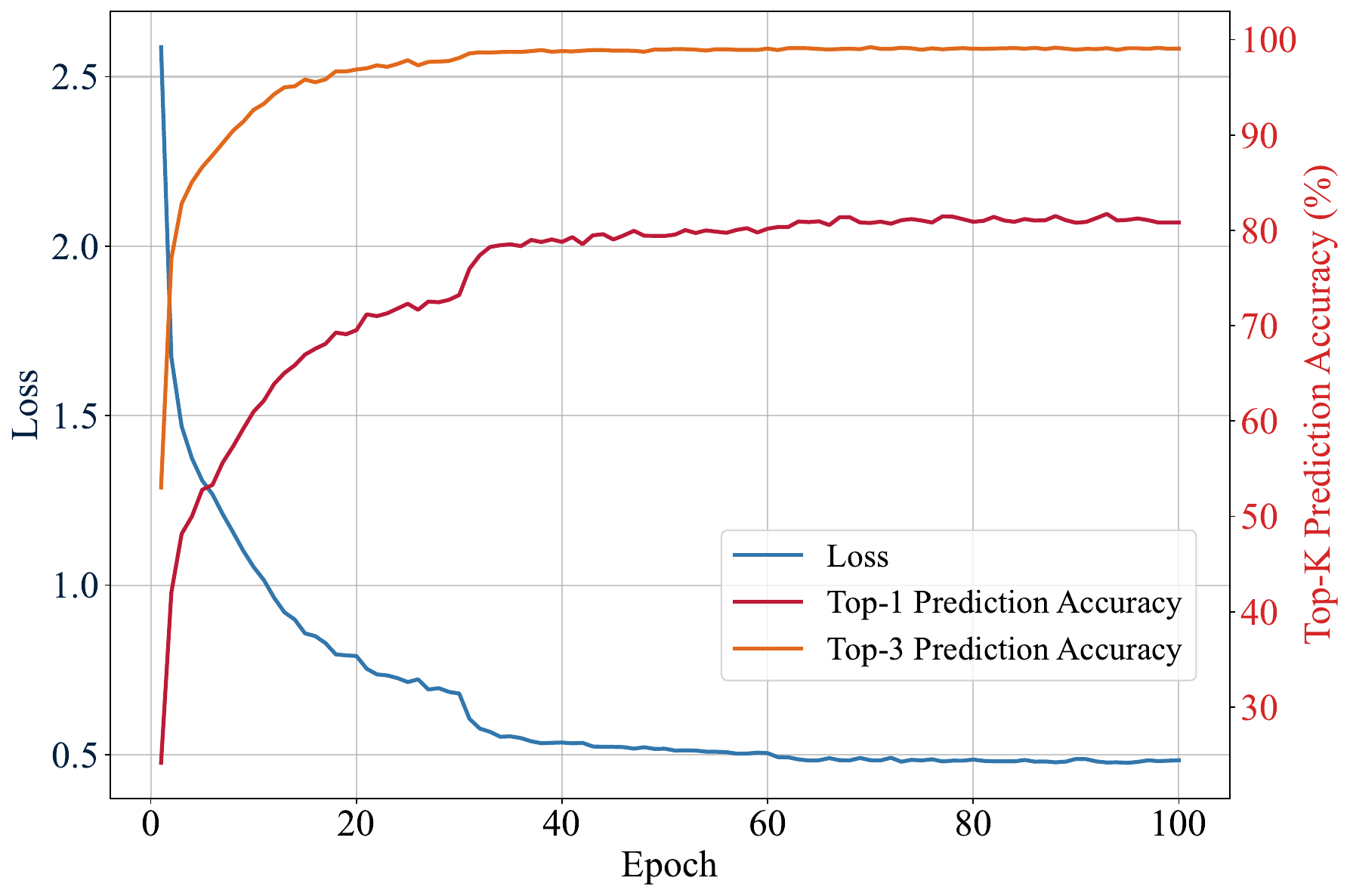}
    \caption{Training convergence analysis of the multi-modal fusion network. The curves depict the cross-entropy loss together with Top-$1$ and Top-$3$ training accuracy over 100 epochs.}
    \label{fig:1-ACC Loss}
\end{figure}
\subsection{Evaluation Metrics}
To comprehensively assess the performance of the proposed multi-modal beam prediction framework from both machine learning and wireless communication perspectives, we adopt three key metrics: Top-$k$ accuracy, SE, and NBG with its cumulative distribution function (CDF).
\subsubsection{\texorpdfstring{Top-$k$}{Top-k} Accuracy}
Since beam alignment is formulated as a classification problem, Top-$k$ accuracy is the primary metric to evaluate the prediction reliability. It measures the probability that the ground-truth optimal beam index $q^\star$ is contained within the set of the Top-$k$ candidates predicted by the model. Let $\mathcal{D}_{\text{test}}$ denote the test set with size $N_{\text{test}}$. For the $i$-th sample, let $\mathcal{S}_k^{(i)}$ be the set of $k$ beam indices with the highest predicted probabilities. The Top-$k$ accuracy is defined as:
\begin{equation}
    \text{Acc}@k = \frac{1}{N_{\text{test}}} \sum_{i=1}^{N_{\text{test}}} \mathbb{1}\left( q^\star_i \in \mathcal{S}_k^{(i)} \right),
    \label{eq:20}
\end{equation}
where $\mathbb{1}(\cdot)$ is the indicator function. A high Top-$1$ accuracy indicates precise alignment, while high Top-$3$ or Top-$5$ accuracies demonstrate the model's ability to narrow down the beam search space effectively, which is crucial for reducing pilot overhead in hierarchical beam search strategies.
\subsubsection{SE}
To bridge the gap between beam prediction accuracy and actual data transmission capacity, we evaluate the Spectral Efficiency based on the measured received power. Consistent with the system model, the spectral efficiency is determined by the effective SNR at the receiver. Let $P_{r}^{(i)}(\mathbf{w})$ denote the received signal power for the $i$-th test sample using beamforming vector $\mathbf{w}$, which aggregates the channel gains across all subcarriers (i.e., $P_{r}^{(i)}(\mathbf{w}) \propto \sum_{k \in \mathcal{K}} |\mathbf{h}_{k,i}^T \mathbf{w}|^2$). In our experiments, these power values are directly obtained from the real-world measurements. The average SE is formulated as:
\begin{equation}
    \text{SE} = \frac{1}{N_{\text{test}}} \sum_{i=1}^{N_{\text{test}}} \log_2 \left( 1 + \rho \cdot P_{r}^{(i)}(\mathbf{w}_{\text{pred}}^{(i)}) \right),
    \label{eq:21}
\end{equation}
where $\rho$ denotes the transmit SNR (corresponding to $P_{\text{tx}}/\sigma_n^2$ in the system model), and $\mathbf{w}_{\text{pred}}^{(i)}$ is the predicted beam. This metric provides a direct assessment of the achievable rate given the selected beam.
\subsubsection{NBG and CDF}
While classification accuracy reflects discrete prediction success, it does not quantify the signal power loss caused by misalignment. We utilize the NBG to strictly evaluate the link quality~\cite{cui2024sensing}. For the $i$-th test sample, let $q^\star_{(i)}$ denote the ground truth optimal beam index derived in Eq. (4), and $\mathbf{w}_{q^\star_{(i)}}$ be the corresponding optimal beam. The NBG is calculated as the ratio of the received power of the predicted beam to that of the optimal beam:
\begin{equation}
    G_{\text{norm}}^{(i)} = \frac{P_{r}^{(i)}(\mathbf{w}_{\text{pred}}^{(i)})}{P_{r}^{(i)}(\mathbf{w}_{q^\star_{(i)}})},
    \label{eq:22}
\end{equation}
where $G_{\text{norm}}^{(i)} \in [0, 1]$. A value close to 1 implies that the predicted beam captures nearly the same energy as the optimal beam, ensuring robust connectivity.

To further analyze the statistical robustness, we examine the CDF of the NBG. The CDF, denoted as $F(x)$, represents the proportion of samples where the normalized gain is below a threshold $x$:
\begin{equation}
    F(x) = \text{Pr}\left( G_{\text{norm}} \le x \right) = \frac{1}{N_{\text{test}}} \sum_{i=1}^{N_{\text{test}}} \mathbb{1}\left( G_{\text{norm}}^{(i)} \le x \right).
    \label{eq:23}
\end{equation}
\begin{figure}[t]
    \centering
    \includegraphics[width=0.5\textwidth]{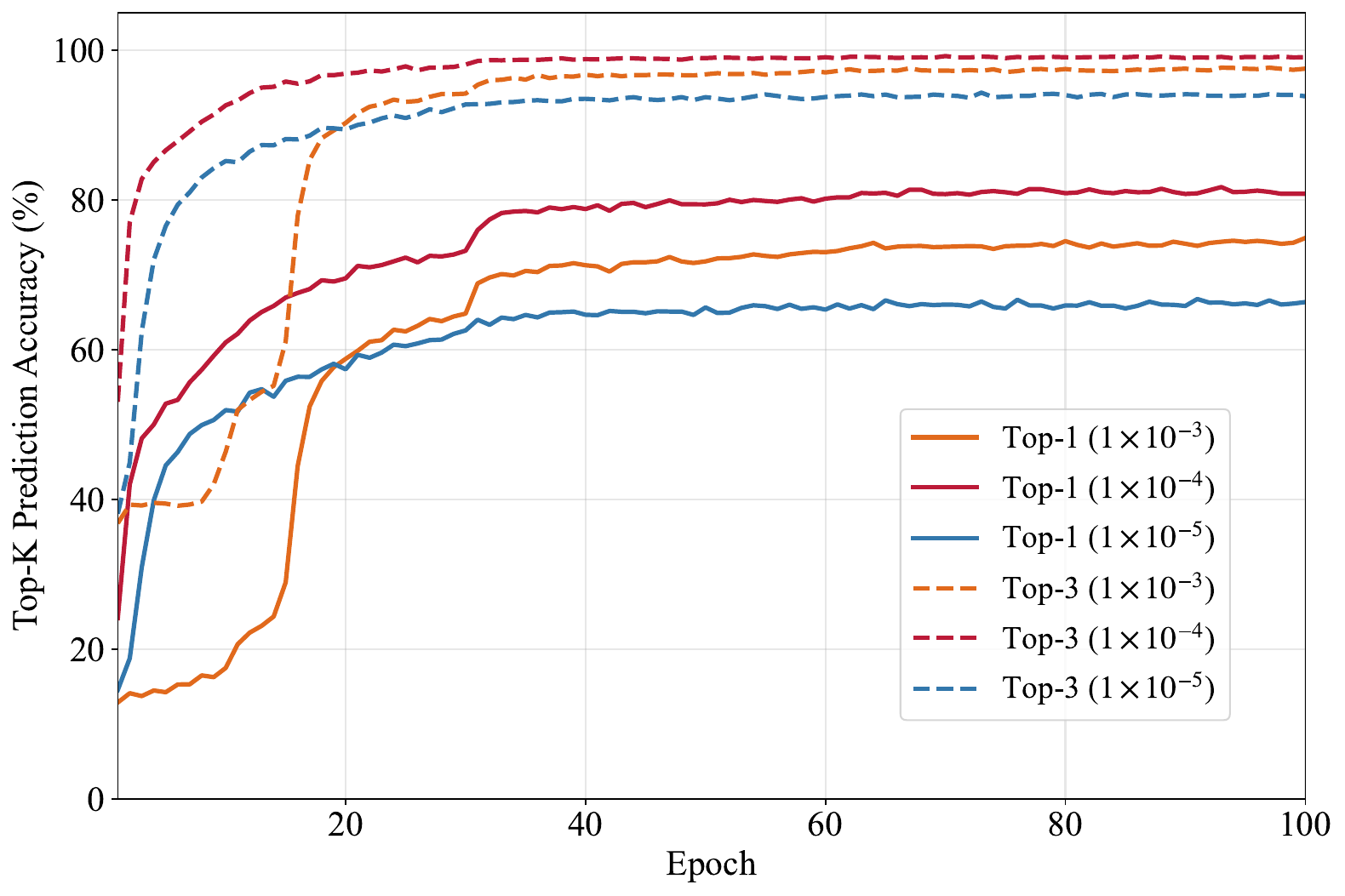}
    \caption{Prediction accuracy comparison under different learning rates. The curves illustrate the evolution of Top-$1$ and Top-$3$ accuracy over 100 epochs for the evaluated learning-rate settings.}
    \label{fig:1-Different-LR}
\end{figure}
\subsection{Training Dynamics and Convergence Analysis}

As shown in Fig.~\ref{fig:1-ACC Loss}, the proposed multi-modal network exhibits a clear and stable convergence trend throughout the training process. At the beginning of training, the loss is approximately 2.6, while the Top-$1$ accuracy is around 24\%. During the first 20 epochs, the loss decreases rapidly to approximately 0.8 and the Top-$1$ accuracy increases to nearly 70\%, indicating that the network quickly learns effective representations from the multi-modal inputs. As training proceeds, the loss continues to decrease and gradually stabilizes, while the prediction accuracy improves correspondingly. By approximately Epoch 60, the loss reaches around 0.5 and the Top-$1$ accuracy exceeds 80\%.

In the later training stage, both the loss and prediction accuracy remain relatively stable, with the model reaching its highest Top-$1$ accuracy at approximately Epoch 93. The overall training trajectory demonstrates effective optimization and stable convergence of the proposed architecture. The consistent improvement of the Top-$1$ and Top-$3$ accuracies further indicates that the learned multi-modal representation becomes progressively more discriminative for beam prediction as training proceeds.
\begin{table*}[t]
  \centering
  \renewcommand{\arraystretch}{1.3} 
  \setlength{\tabcolsep}{10pt}      
  \caption{Ablation Studies Comparison across Different Modules}
  \label{tab:ablation_main}
  \begin{tabular*}{\textwidth}{@{\extracolsep{\fill}} l l ccccc }
    \toprule
    \textbf{Module} & \textbf{Method} & \textbf{Top-$1$ (\%)} & \textbf{Top-$2$ (\%)} & \textbf{Top-$3$ (\%)} & \textbf{Top-$4$ (\%)} & \textbf{Top-$5$ (\%)} \\
    \midrule
    \multirow{5}{*}{\textbf{CNN}} 
      & MLP            & 69.58 & 89.03 & 95.92 & 98.20 & 99.21 \\
      & ResNet         & 78.45 & 95.48 & 99.21 & 99.56 & 99.74 \\
      & ViT            & 68.70 & 88.45 & 95.70 & 97.89 & 99.21 \\
      & MLP-Mixer      & 70.41 & 89.16 & 95.70 & 98.29 & 99.21 \\
      & Proposed-CNN   & 79.72 & 95.65 & 99.25 & 99.78 & 99.87 \\
    \midrule
    \multirow{4}{*}{\textbf{Transformer}} 
      & MLP                  & 78.53 & 94.82 & 99.08 & 99.60 & 99.91 \\
      & CNN                  & 77.61 & 95.17 & 98.90 & 99.60 & 99.82 \\
      & LSTM                 & 77.74 & 95.04 & 98.90 & 99.60 & 99.82 \\
      & Proposed-Transformer & 79.72 & 95.65 & 99.25 & 99.78 & 99.87 \\
    \midrule
    \multirow{4}{*}{\textbf{Cross-Attention}} 
      & Concat     & 76.78 & 93.28 & 98.38 & 99.47 & 99.69 \\
      & ADD        & 75.77 & 92.05 & 97.81 & 99.17 & 99.60 \\
      & Self-Attention & 76.51 & 93.72 & 98.38 & 99.30 & 99.69 \\
      & Weight     & 76.43 & 92.10 & 97.59 & 98.99 & 99.60 \\
      & Proposed-Cross-Attention & 79.72 & 95.65 & 99.25 & 99.78 & 99.87 \\
    \bottomrule
  \end{tabular*}
\end{table*}
\subsection{Hyperparameter Tuning and Ablation Analysis}
To investigate the effects of hyperparameter selection and individual architectural components, this section presents a two-fold experimental analysis. First, we investigate the impact of the learning rate to determine an appropriate configuration for achieving high prediction accuracy. Second, we conduct comprehensive ablation studies to evaluate the contribution of each core component, including the visual encoder, kinematic encoder, and the Cross-Attention fusion mechanism, by benchmarking them against standard baselines.
\begin{figure}[t]
    \centering
    \includegraphics[width=0.5\textwidth]{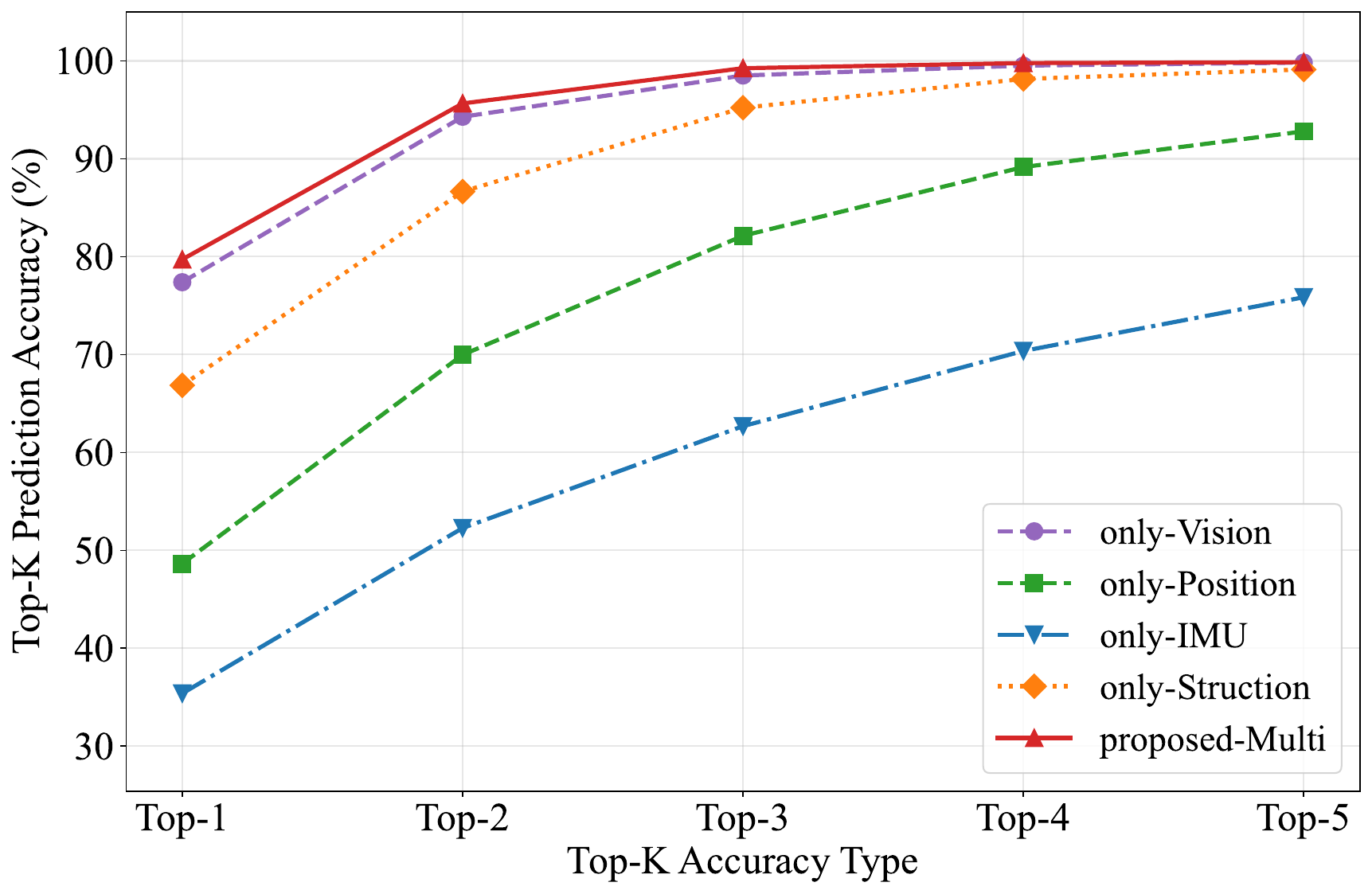}
    \caption{Comparison of beam prediction accuracies across different sensing modalities. The curves illustrate the Top-$1$ to Top-$5$ performance trends obtained by the proposed multi-modal fusion framework and other single-modal baselines.}
    \label{fig:2-Single}
\end{figure}
\subsubsection{Performance Analysis under Different Learning Rates}
To determine the optimal learning-rate configuration for training stability and convergence speed, we conducted a comparative experiment using different learning rates. As illustrated in Fig.~\ref{fig:1-Different-LR}, the learning rate plays a pivotal role in the convergence behavior and final predictive performance of the model. The curve corresponding to a learning rate of $1 \times 10^{-4}$ demonstrates the most robust performance, achieving the highest Top-$1$ and Top-$3$ accuracies while maintaining training stability. In contrast, a higher learning rate of $1 \times 10^{-3}$ leads to less stable convergence; although it learns rapidly in the initial phase, the larger step size causes noticeable oscillations and results in lower final prediction accuracy.

Conversely, the lower learning rate of $1 \times 10^{-5}$ exhibits slower convergence within the designated training epochs. Consequently, $1 \times 10^{-4}$ was selected as the learning rate for all subsequent experiments in this study. This setting provides a favorable balance between convergence speed and training stability for the proposed CNN--Transformer architecture. 
\begin{figure}[t]
    \centering
    \includegraphics[width=0.5\textwidth]{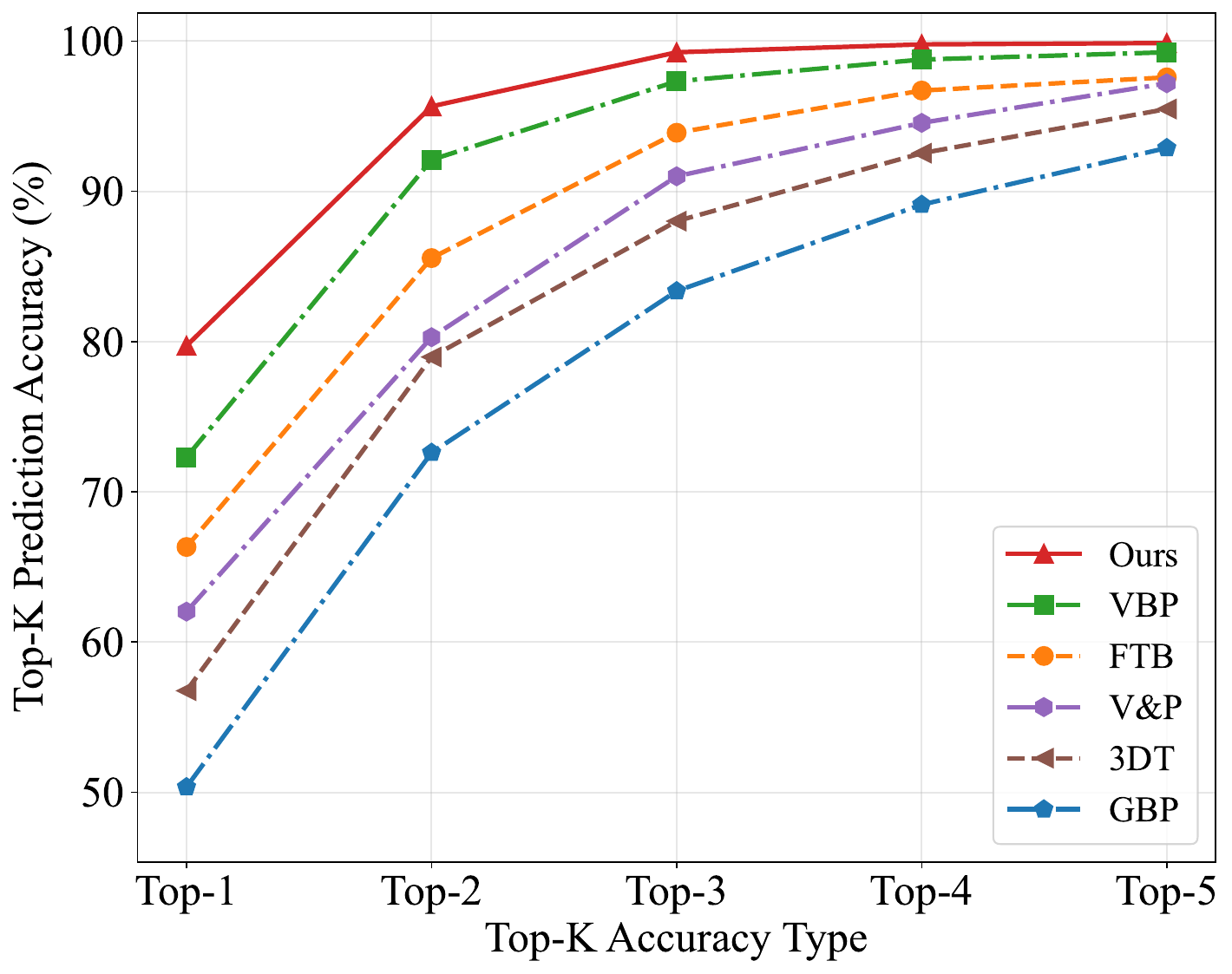}
   \caption{Comparison of Top-$k$ prediction accuracy between the proposed method and selected existing baselines, including GBP~\cite{position2}, V\&P~\cite{multi1}, 3DT~\cite{cui2024sensing}, VBP~\cite{comparison}, and FTB~\cite{zhao2025fl}.}
    \label{fig:2-Acc}
\end{figure}
\subsubsection{Ablation Study and Analysis of Key Components}
We benchmarked the proposed visual, kinematic, and fusion modules against a comprehensive set of baselines to evaluate the contribution of each architectural component. As detailed in Table \ref{tab:ablation_main}, the proposed architecture demonstrates robust feature extraction capabilities, achieving a Top-$1$ accuracy improvement ranging from 1.27\% to 11.02\% in the visual domain compared to backbones such as ResNet, ViT, and MLP-Mixer, and a gain of 1.19\%–2.11\% in the kinematic domain against LSTM, CNN, and MLP baselines. Overall, the proposed configuration achieves competitive Top-$k$ performance, while providing the highest Top-$1$ accuracy among the evaluated alternatives. These results show that the proposed CNN achieves higher prediction accuracy than the evaluated ResNet, ViT, and MLP-Mixer alternatives under the considered experimental setting. Similarly, the Transformer-based kinematic encoder achieves higher prediction accuracy than the evaluated LSTM, CNN, and MLP alternatives, demonstrating its effectiveness in transforming and refining heterogeneous kinematic features for beam prediction.

The effect of the fusion strategy is further examined by comparing different interaction mechanisms. The proposed Cross-Attention module yields a substantial Top-$1$ accuracy gain of 2.94\%–3.95\% over other fusion schemes, including naive Concatenation, element-wise Addition, Weighted fusion, and Self-Attention, while also securing the highest accuracies across Top-$2$ to Top-$5$ metrics. Compared with these alternative fusion schemes, the proposed Cross-Attention mechanism provides a learned interaction between the visual and kinematic embeddings. In the implemented configuration, the visual embedding serves as the Query, while the kinematic embedding provides the Key and Value, enabling the two modality representations to be integrated before beam classification.

\subsection{Comprehensive Performance Comparison and Scenario Analysis}
\subsubsection{Comparison with Single-Modal Baselines}
To quantify the benefit of integrating heterogeneous sensing sources, we conducted a comparative analysis against single-modal baselines. As presented in Fig.~\ref{fig:2-Single}, the proposed multi-modal framework achieves a Top-$1$ accuracy of 79.72\%, surpassing all single-modal methods by margins ranging from 2.33\% to 44.34\%. Specifically, it outperforms the vision-only baseline by 2.33\% and the structure-only method (integrating position and IMU information) by 12.86\%, demonstrating the benefit of combining visual and kinematic information.

This superiority extends consistently to the Top-$2$ through Top-$5$ metrics. The proposed method achieves a Top-$2$ accuracy of 95.65\% and a Top-$3$ accuracy of 99.25\%, effectively reducing the beam search space while maintaining high reliability. The Top-$5$ accuracy further reaches 99.87\%. These results demonstrate that the complementary fusion of visual and kinematic information improves beam prediction performance relative to the evaluated single-modal configurations.
\begin{figure}[t]
    \centering
    \includegraphics[width=0.5\textwidth]{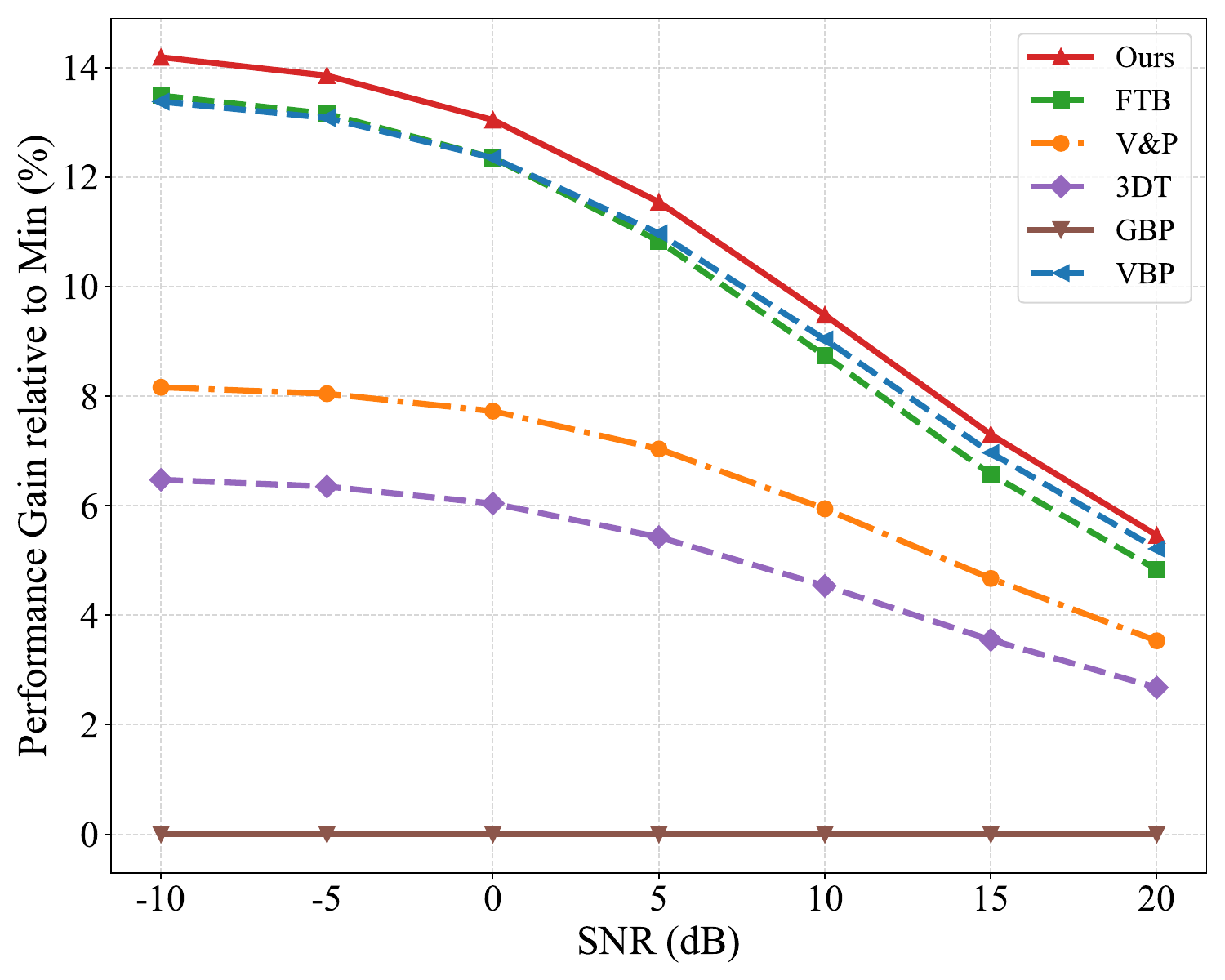}
    \caption{Comparison of SE performance gain under different SNR conditions. The vertical axis represents the percentage of performance improvement relative to the minimum baseline. The results indicate that the proposed method consistently yields the highest SE gain across the entire SNR range.}
    \label{fig:2-SE}
\end{figure}
\subsubsection{Accuracy Comparison with other Models}
To evaluate the proposed framework against selected existing beam prediction methods, we conducted a comparative study. As shown in Fig.~\ref{fig:2-Acc}, the proposed method achieves a Top-$1$ accuracy of 79.72\%, exceeding the evaluated baselines by 7.42\% to 29.37\%. Specifically, it exceeds VBP (72.30\%) by 7.42\%, FTB (66.33\%) by 13.39\%, V\&P (62.03\%) by 17.69\%, 3DT (56.76\%) by 22.96\%, and GBP (50.35\%) by 29.37\%. This performance advantage extends consistently across the Top-$2$ to Top-$5$ metrics. The proposed model attains a Top-$2$ accuracy of 95.65\% and a Top-$3$ accuracy of 99.25\%, consistently exceeding VBP (92.10\% and 97.32\% respectively) and FTB (85.56\% and 93.90\%). For Top-$5$, the proposed method reaches an accuracy of 99.87\%. In contrast, GBP saturates at a much lower Top-$5$ accuracy of 92.89\%, while V\&P and 3DT also lag behind, reaching only 97.19\% and 95.48\% respectively.

The performance of the proposed framework benefits from the joint use of visual embedding learning, kinematic feature encoding, and cross-modal fusion. First, the CNN module extracts hierarchical spatial representations from the RGB observations for subsequent beam prediction. Second, the Transformer-based kinematic encoder transforms and refines the heterogeneous UAV state features into a compact latent representation for multi-modal fusion. Finally, the Cross-Attention fusion module provides a learned interaction between the visual and kinematic embeddings. The visual embedding is used as the Query, while the kinematic embedding provides the Key and Value, after which the resulting features are further combined through residual fusion.
\begin{figure}[t]
    \centering
    \includegraphics[width=0.5\textwidth]{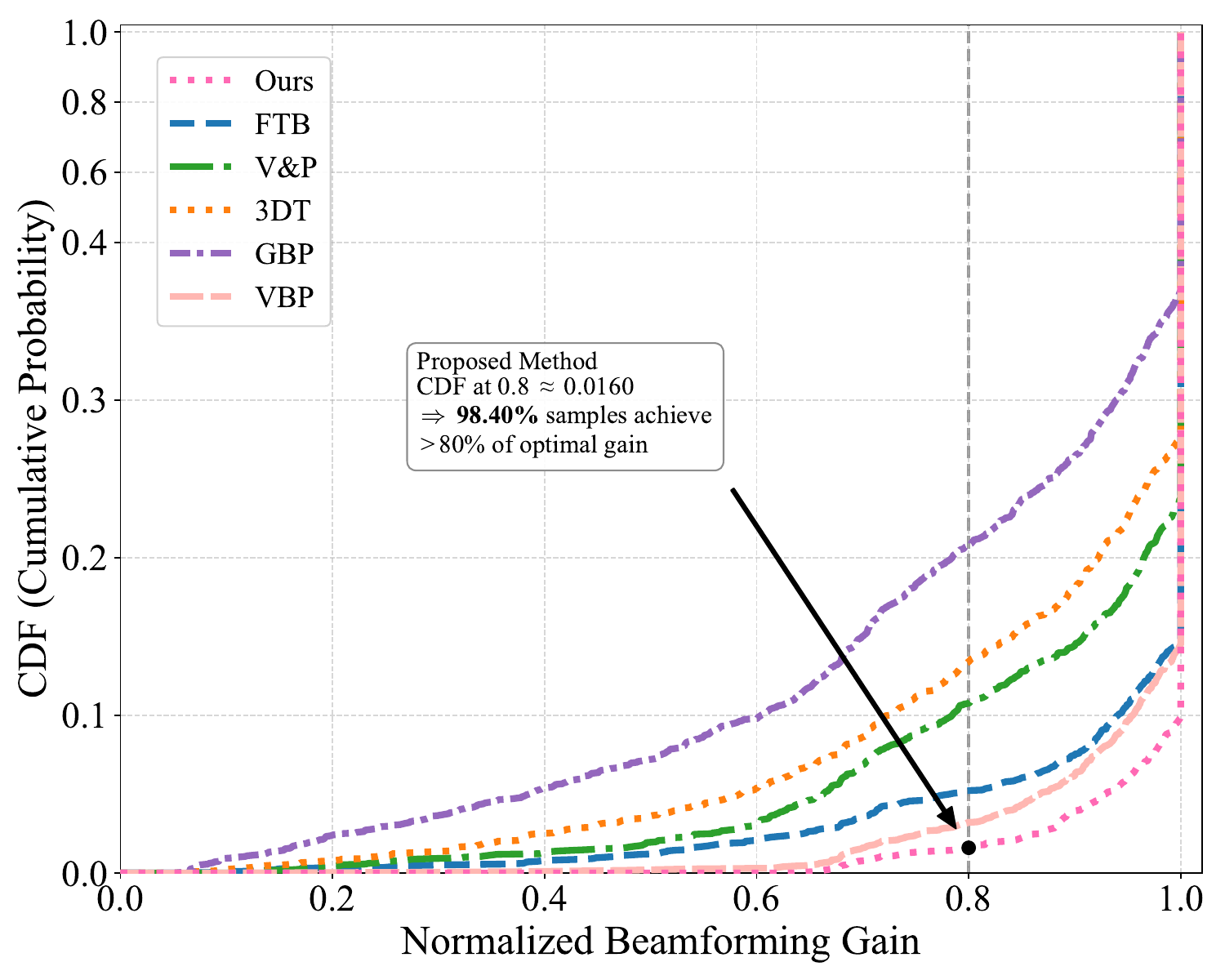}
    \caption{Comparison of the CDF of NBG for the evaluated methods. A smaller CDF value at a given high-gain threshold indicates a larger proportion of samples achieving NBG above that threshold.}
    \label{fig:2-CDF}
\end{figure}
\subsubsection{SE Comparison with other Models}
While classification accuracy evaluates beam prediction performance from a classification perspective, Spectral Efficiency further reflects the communication performance associated with the selected beam. As illustrated in Fig.~\ref{fig:2-SE}, the proposed framework achieves the highest SE gain among the evaluated methods across the considered SNR range. At an SNR of $-10$ dB, the proposed method achieves a relative gain of 14.19\%, compared with 6.47\% for 3DT and 8.16\% for V\&P. This result demonstrates favorable SE performance of the proposed method under low-SNR conditions.

As the SNR increases, the proposed method continues to achieve favorable SE performance. At an SNR of 0 dB, it achieves a gain of 13.04\%, compared with 6.04\% for 3DT and 12.35\% for FTB. At 20 dB, the proposed method achieves a gain of 5.46\%, while VBP achieves 5.21\%. These results demonstrate that the proposed method maintains favorable SE performance across the evaluated SNR range in dynamic UAV environments.
\begin{figure}[t]
    \centering
    \includegraphics[width=0.5\textwidth]{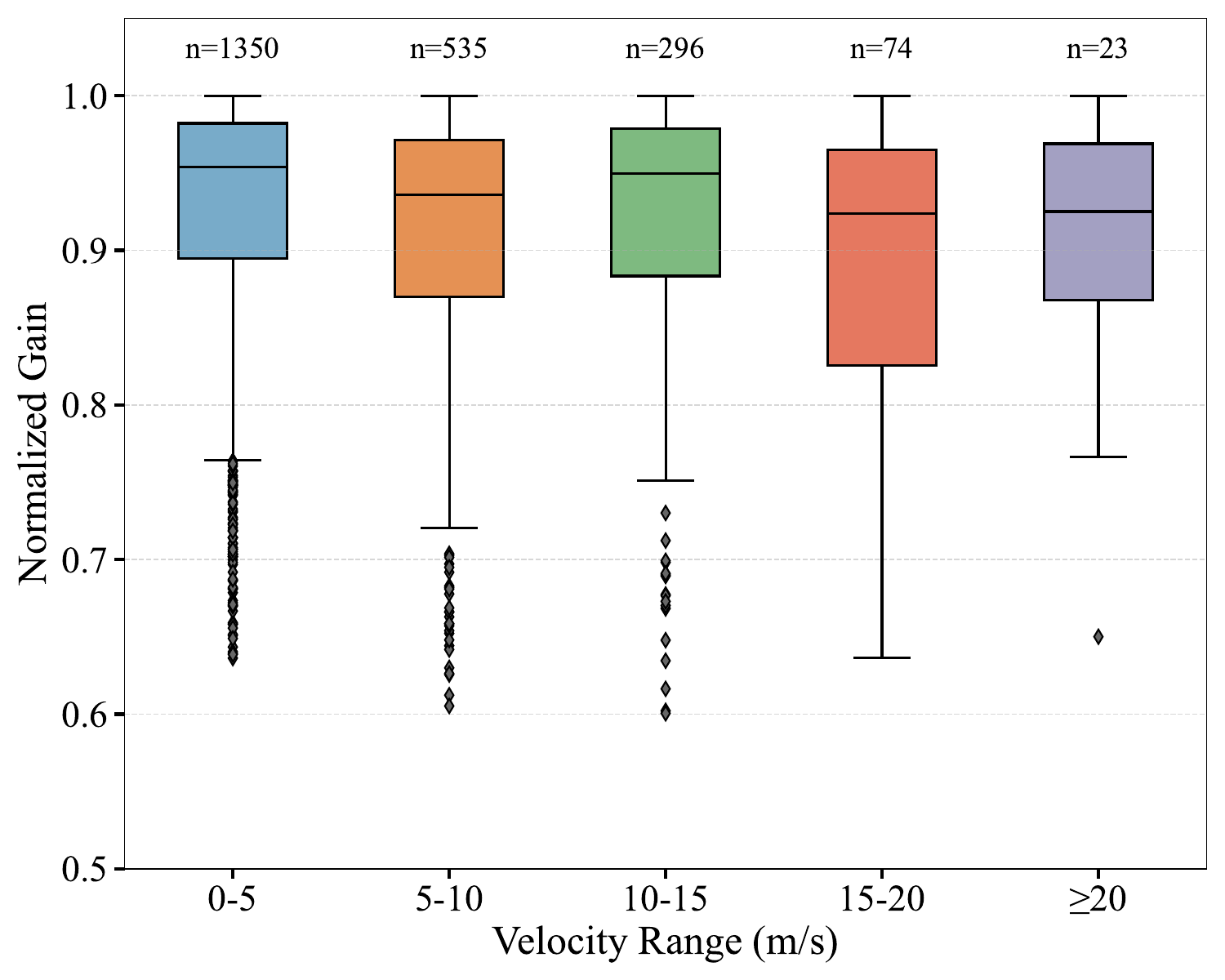}
    \caption{Impact of UAV flight velocity on the NBG. The results demonstrate that the proposed multi-modal framework maintains robust beam alignment quality under high-speed conditions.}
    \label{fig:2-Box}
\end{figure}
\subsubsection{NBG Comparison with other Models}
To strictly evaluate the robustness of beam alignment and the quality of the established links, we conducted a CDF analysis of the NBG. This metric quantifies the received-power ratio between the predicted beam and the optimal beam, where a value of 1.0 indicates that the predicted beam achieves the same received power as the optimal beam. As illustrated in Fig.~\ref{fig:2-CDF}, the proposed multi-modal framework demonstrates superior reliability. Under a strict performance threshold of 0.8 (i.e., achieving at least 80\% of the optimal power), our method maintains an exceptional success rate of 98.40\%. In contrast, other competitive baselines show varying degrees of degradation: the VBP achieves 96.79\%, while the FTB and V\&P models lag behind at 94.77\% and 89.23\% respectively, with the GBP approach dropping to 79.24\%.

The advantage of the proposed method becomes even more pronounced under near-optimal conditions. When the criterion is raised to a highly challenging threshold of 0.9, our model still secures a success rate of 96.11\%, significantly outperforming the second-best VBP (93.82\%) and the FTB model (92.51\%). Other multi-modal attempts like 3DT and V\&P struggle to maintain high-quality links in this regime, with success rates falling to 81.97\% and 85.57\% respectively. These results demonstrate that the proposed method more frequently selects beams whose received power is close to that of the optimal beam.
\begin{figure}[t]
    \centering
    \includegraphics[width=0.5\textwidth]{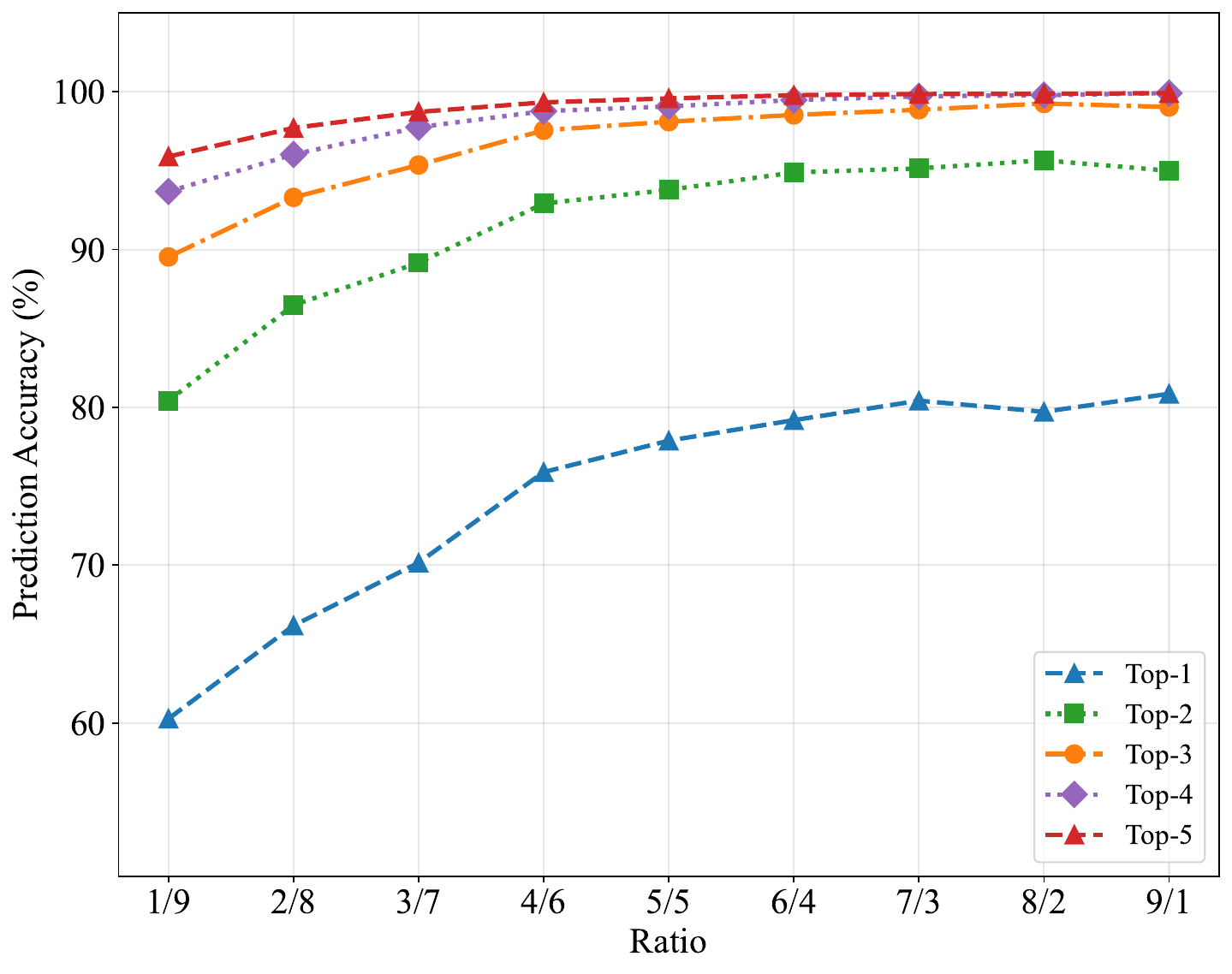}
    \caption{Comparison of Top-$k$ prediction accuracy under different training set ratios. The figure illustrates the Top-$1$ to Top-$5$ accuracy trends corresponding to different training-testing split ratios.}
    \label{fig:2-Ratio}
\end{figure}
\subsection{Performance Analysis across UAV Velocity Ranges}
To evaluate the performance of the proposed framework under different UAV mobility levels, we analyzed the NBG distribution across five velocity intervals ranging from low-speed motion to high-speed flight ($\geq20$ m/s). As shown in Fig.~\ref{fig:2-Box}, the proposed method maintains relatively stable NBG performance across the evaluated velocity intervals. The median gain remains consistently high across all velocity bins, fluctuating only slightly between 0.9538 (0-5 m/s) and 0.9251 ($\ge$20 m/s). This moderate degradation indicates that the proposed multi-modal framework maintains favorable beam-selection performance as the UAV velocity increases.
\begin{table}[t]
    \centering
    \renewcommand{\arraystretch}{1.5}
    \setlength{\tabcolsep}{12pt}      
    \caption{Model Complexity and Computational Analysis}
    \label{tab:model_complexity}
    \begin{tabular}{lc}
        \toprule
        \textbf{Metric} & \textbf{Value} \\
        \midrule
        CNN Parameters & 52,933,632 \\
        Transformer Parameters & 6,309,376 \\
        Fusion Layer Parameters & 3,153,920 \\
        Classifier Parameters & 1,115,200 \\
        \textbf{Total Parameters} & \textbf{63,512,128} \\
        Model Size (MB) & 242.28 \\
        Computational Cost (MMACs) & 2944.12 \\
        Computational Cost (MFLOPs) & 5888.25 \\
        \bottomrule
    \end{tabular}
\end{table}

Furthermore, the compactness of the box distributions highlights the robustness of our approach. The interquartile range (IQR), representing the middle 50\% of the data, remains stable even in the most challenging high-velocity bracket ($\ge$20 m/s), where the 25th percentile is still as high as 0.8678. Although a slight increase in variance is observed as velocity increases (the standard deviation rises from 0.081 to 0.092), the minimum NBG remains above 0.60 across the evaluated velocity ranges. These results demonstrate that combining visual context and kinematic state information helps maintain beam prediction performance across different UAV velocity ranges.

\subsection{Data Sensitivity under Different Training Ratios}
To evaluate the model's sensitivity to the amount of training data, we assessed the classification performance across training/testing ratios ranging from 1/9 to 9/1. As illustrated in Fig.~\ref{fig:2-Ratio}, experimental results indicate that as the proportion of training data gradually increases, all Top-$k$ metrics exhibit a steady growth trend. This trend indicates that the prediction performance improves as more training samples are provided, which is consistent with commonly observed data-scaling behavior in deep learning models~\cite{hestness2017deep}. Notably, the model retains useful Top-$k$ prediction performance even at the smallest evaluated training ratio of 1/9. This result indicates that the proposed framework can learn useful multi-modal representations from a limited number of training samples.

Furthermore, the progression of Top-$k$ metrics demonstrates high data efficiency. The Top-$3$ to Top-$5$ accuracies converge rapidly, reaching high levels even with small training partitions. This indicates the model's ability to reliably narrow down the candidate beam space with limited data. Meanwhile, the Top-$1$ accuracy shows steady refinement as data volume increases, reflecting improved discrimination of fine-grained spatial features. These findings demonstrate favorable prediction performance under different training-data proportions and indicate the potential of the proposed model in data-limited scenarios.
\begin{figure}[t]
    \centering
    \includegraphics[width=0.5\textwidth]{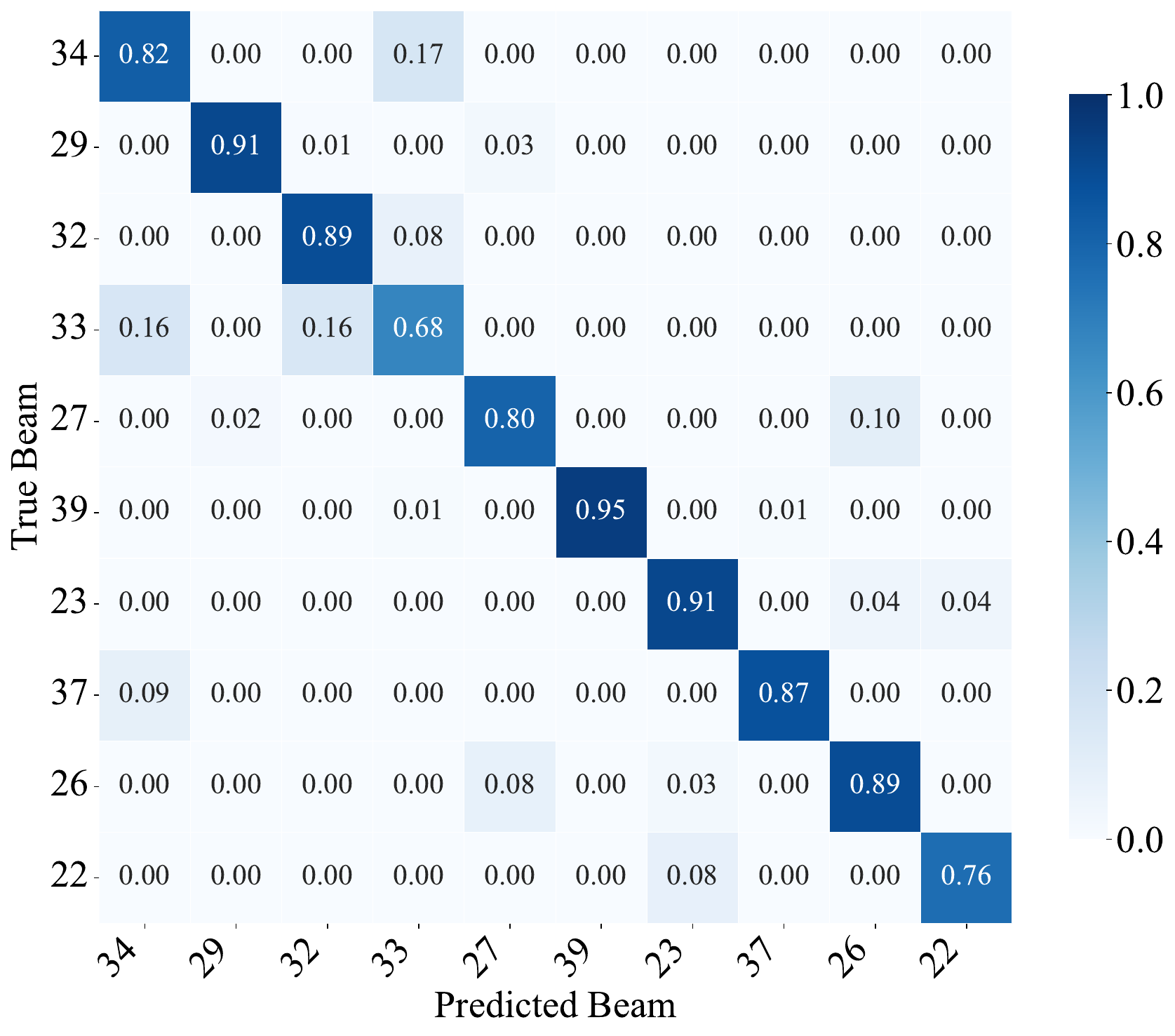}
    \caption{Confusion matrix of beam prediction results on the test set. The heatmap illustrates the classification accuracy for each beam index, where the diagonal elements represent the correct predictions.}
    \label{fig:2-Confusion}
\end{figure}
\subsection{Confusion Matrix Analysis}
To conduct a fine-grained evaluation of classification performance and investigate inter-class discriminability, we visualized the confusion matrix for the beam classes included in the analysis, as shown in Fig.~\ref{fig:2-Confusion}. The matrix exhibits a strong diagonal dominance, indicating that the predicted beam directions align highly with the ground truth. Specifically, Beam 39, Beam 29, and Beam 23 achieve diagonal accuracies of 0.95, 0.91, and 0.91, respectively. These results indicate strong class-wise discrimination for these beam indices.

Beyond general accuracy, the analysis highlights the model's robustness in distinguishing physically adjacent beam pairs, a scenario where spatial overlap typically induces misclassification. For instance, in the highly correlated pair of Beam 34 and Beam 33, the model maintains a robust accuracy of 0.82 for Beam 34, effectively containing the misclassification rate to Beam 33 at 0.17. Similarly, for Beam 27, despite the proximity of Beam 26, the model secures an accuracy of 0.80, limiting the confusion to just 0.10. These results show that the model can distinguish several neighboring beam classes, while the remaining errors are mainly concentrated between nearby beam indices.

\subsection{Computational Complexity Analysis}
Table~\ref{tab:model_complexity} presents a detailed breakdown of the model's parameters and computational overhead. The CNN-based visual encoder contains approximately 52.9 million parameters. The parameter distribution shows that a substantial portion of the model capacity is allocated to visual feature extraction through the CNN-based encoder. The complete model contains 63,512,128 parameters and occupies approximately 242.28 MB.

In terms of runtime efficiency, the model exhibits a computational cost of 2944.12 million multiply--accumulate operations (MMACs) and 5888.25 mega floating-point operations (MFLOPs) per inference. These values provide a quantitative characterization of the computational workload required by the proposed architecture. The resulting computational profile provides a quantitative reference for future implementation and optimization on edge computing platforms.
\section{Conclusion}
This paper presents a multi-modal sensing-assisted beam prediction framework for highly dynamic LAWN. By integrating visual and kinematic features through a Cross-Attention-based fusion mechanism, the proposed method improves beam prediction performance in dynamic UAV scenarios. Experimental results on the real-world DeepSense 6G dataset demonstrate a Top-$1$ accuracy of 79.72\% and a Top-$3$ accuracy of 99.25\%, outperforming the evaluated baselines under the considered experimental setting. Furthermore, the SE, NBG, and computational complexity results demonstrate favorable communication performance together with a quantified computational cost.

\vspace{11pt}
\bibliographystyle{IEEEtran}
\bibliography{IEEEabrv, ref}
\end{document}